\documentclass{l4dc2027}
\makeatletter
\renewcommand\ps@jmlrtps{%
  \let\@mkboth\@gobbletwo
  \def\@oddhead{\scriptsize Preprint\hfill}%
  \let\@evenhead\@oddhead
  \def\@oddfoot{\@titlefoot}%
  \let\@evenfoot\@oddfoot
}
\renewcommand*{\@titlefoot}{\scriptsize\copyright\space\@jmlr@authors.\hfill\@reprint}
\makeatother

\title[Preference-Driven Curation]{Preserving User Agency in Preference-Driven Curation}
\usepackage{times}

 \coltauthor{\Name{Philipp Gr\"{u}nter} \Email{grunter@kth.se}\\
  \Name{Ezzat Elokda} \Email{elokda@kth.se}\\
  \Name{Karl Henrik Johansson} \Email{kallej@kth.se}\\
  \Name{Angela Fontan} \Email{angfon@kth.se}\\
  \addr Department of Decision and Control Systems, KTH Royal Institute of Technology, Stockholm, Sweden, and Digital Futures, Stockholm, Sweden.}

\usepackage[utf8]{inputenc}
\usepackage[T1]{fontenc}
\usepackage{mathtools}
\usepackage{tikz}
\usepackage{wrapfig}
\usetikzlibrary{positioning,fit,calc,arrows.meta}
\usepackage{pgfplots}
\pgfplotsset{compat=1.18}
\usepgfplotslibrary{fillbetween,groupplots}

\newcommand{\R}{\mathbb{R}}
\newcommand{\E}{\mathbb{E}}

\newcommand{\X}{\mathcal{X}}
\newcommand{\C}{\mathcal{C}}

\newcommand{\pref}{x}
\newcommand{\Pref}{\X}

\newcommand{\param}{\theta}
\newcommand{\Param}{\Theta}

\newcommand{\KL}{\mathrm{KL}}
\newcommand{\piref}{{\pi^{\mathrm{ref}}}}

\usepackage{xcolor}

\begin{document}

\maketitle

\begin{abstract}%
Navigating the vast landscape of available content on online platforms is inherently hard for users, whose knowledge of content relevance is limited by the fact that rewards may only be assessed after consumption. Moreover, long-term planning is complicated since future preferences depend on the consumed content.
An algorithmic curator can help users choose relevant content and maximize lifetime reward. At the same time, such a system can hide relevant content, thereby compromising the users' agency over their preference evolution.
In this work, we introduce a curation system designed to preserve users' agency over their preference evolution. We formalize this requirement as a constraint on the user's choice distribution under curation, and analyze the resulting trade-off between reward maximization and choice diversity. Moreover, we show how to certify this constraint when learning a curator and investigate the influence of the curator's planning horizon on the distribution of preferences in the population.
Besides a fundamental trade-off, our results show that effective curation systems can be designed to act in users' long-term welfare, by maintaining user agency and limiting the influence on the preference distribution in the population.
\end{abstract}


\section{Introduction}

Digital platforms and AI systems today increasingly mediate users' access to and browsing of information, potentially also shaping users' interactions and decision-making through algorithmic personalized recommendations \citep{glickmanHowHumanAI2025, grunterPersonalRecommendationsSocial2026}. In particular, users of online platforms are exposed to an enormous volume of content, and to navigate the content space they rely on algorithmic curation systems to mediate their consumption based on their preferences.
It is important to realize that the content users consume shapes their future preferences, thereby creating a feedback loop driven by the consumption choices and the curation system \citep{chaneyHowAlgorithmicConfounding2018, jiangDegenerateFeedbackLoops2019, paganClassificationFeedbackLoops2023}.

The design of such systems is therefore critical. Ideally, a curator acting in users' interests and long-term welfare can guide users to make good consumption choices and in this way improve individual outcomes. Indeed, while it is hard for users to estimate their future preferences \citep{loewensteinProjectionBiasPredicting2003}, a central curator can help users find relevant content and collect high lifetime reward, where the curator's horizon determines how far ahead it plans when making recommendations. Yet, the same curation system can also hide relevant content and reduce consumption diversity \citep{holtzEngagementDiversityConnectionEvidence2020}. Furthermore, planning ahead can incentivize manipulation, bearing the risk of homogenizing the population by steering every user to the same preferences \citep{kruegerHiddenIncentivesAutoInduced2020}.

These risks arise from the curator's ability to shape users' preferences, and thus motivate the design of a curation system that leaves users with agency over their preference evolution. Doing so, however, requires addressing the challenge of classifying a \emph{natural} preference evolution \citep{carrollEstimatingPenalizingInduced2022, kasirzadehUserTamperingReinforcement2023}.
In this paper, we address this design problem as follows. Instead of defining natural shifts, we formulate a constraint based on the Kullback--Leibler (KL) divergence that limits the curator's influence on the choice distribution of the user, thereby preserving user agency over their preference evolution. In practice, however, the dynamics describing users' preference evolution are not directly observable or known by either users or curation systems. To address this, we show how to learn a curator that satisfies this constraint without knowledge of the true preference dynamics. Lastly, we investigate the influence of this constraint and the planning horizon on the preference distribution in the users' population.

Recent research has increasingly analyzed recommender systems as control systems by modeling the closed-loop dynamics between the curator's recommendations, consumption choices, and preference evolution \citep{rossiClosedLoopOpinion2022, davidsonModellingClosedLoopDynamics2026}, synthesizing different types of controllers \citep{sprengerControlStrategiesRecommendation2024, marianoOptimalControlSynthesis2026} and using these approaches for challenges like misinformation mitigation \citep{paganMisinformationMitigationSocial2026} or polarization \citep{chandrasekaranNetworkAwareRecommenderSystem2026}.
See \citet{pasqualeRecommenderSystemsControl2026} for a recent survey.
The preference dynamics are central to the design and evaluation of user-welfare-based curation systems, even when not directly observable. Recent work has studied how to model the preference dynamics using, e.g., statistical models \citep{sannapassinoWhereNextDynamic2021} or dynamical systems \citep{deanPreferenceDynamicsPersonalized2022, curmeiPsychologicallyGroundedDynamicPreference2022} and we refer to \citet{deanAccountingAIUsers2024} for an overview.
While these works help to formalize the feedback mechanisms, they do not show how the user can maintain agency over this feedback loop.
\citet{carrollEstimatingPenalizingInduced2022} estimate natural preference trajectories and penalize deviations from these, and validate this idea in simulation. The concept of user agency in recommender systems has also been studied through reachability analysis, where agency is lost when a user is not exposed to certain content, no matter how they interact with the platform \citep{deanRecommendationsUserAgency2020,curmeiQuantifyingAvailabilityDiscovery2021}. Our proposed curation model allows for rigorous analysis, and we formulate user agency as a constraint on how much the curator can modify the users' consumption choices, which can be directly incorporated in the design of algorithmic curation systems.

\paragraph{Contributions.}
This paper makes the following contributions. We first formulate content curation for users with heterogeneous preference dynamics and a shared reward as a control problem. Based on users' preferences and estimated reward, we use a consumption choice model that allows us to pose a constraint ensuring users maintain agency over their preference evolution. Second, we derive a fundamental trade-off between maximizing reward and choice diversity (Theorem~\ref{thm:entropy_reward_diversity}) and propose a receding-horizon curator with a short horizon to limit homogenization. Third, we provide a condition to certify the agency constraint when the preference dynamics and the reward are unknown (Theorem~\ref{thm:range}), which allows learning a curator while satisfying the constraint.
Finally, we illustrate in simulations that our approach is effective in increasing rewards while preserving agency.

\paragraph{Outline.}
Section~\ref{sec:problem_formulation} formulates the problem and introduces the novel content curator model. Section~\ref{sec:diversity_vs_reward} analyzes the trade-off between reward and choice diversity, and introduces the receding-horizon curator. Section~\ref{sec:model_free_curation} explains how to learn an agency-constrained curator. Section~\ref{sec:simulations} presents simulation results, and Section~\ref{sec:conclusion} concludes the paper.

\paragraph{Notation.}
We write $\|\cdot\|$ for the Euclidean norm, $v^{(j)}$ for the $j$-th component of a vector $v$, $I$ for the identity matrix and $\mathrm{diag}(\cdot)$ for the diagonal matrix with the given entries. For a set $A$, $\mathbf{1}_A$ is its indicator function. For a distribution $\pi$ and a function $g$ on $\C$, $c\sim\pi$ means that $c$ is distributed according to $\pi$ and $\E_\pi[g]=\E_{c\sim\pi}[g(c)]=\int_\C g(c)\,\pi(c)\,dc$ is the expectation. We write $\pi(A)=\int_A\pi(c)\,dc$ for $A\subseteq\C$. We write $p\propto q$ if $p$ and $q$ are equal up to a normalizing constant. A distribution $\sigma$ is absolutely continuous with respect to $\pi$, $\sigma\ll\pi$, if $\pi(A)=0$ implies $\sigma(A)=0$. The KL divergence is $\KL(\sigma\,\|\,\pi)=\int_\C\sigma(c)\log\big(\sigma(c)/\pi(c)\big)\,dc$ if $\sigma\ll\pi$, and $\KL(\sigma\,\|\,\pi)=\infty$ otherwise.

\section{Problem Formulation}\label{sec:problem_formulation}
\begin{figure}[!t]
	\centering
	\begin{tikzpicture}[
    >={Stealth[length=2mm]},
    every node/.style={font=\small},
    block/.style={draw, thick, rounded corners=2pt, align=center,
      inner xsep=6pt, inner ysep=5pt, minimum height=0.9cm},
    wire/.style={->, thick},
  ]

  \node[block] (choice)
    {Content choice\\[1pt]
     $c\sim\sigma(\cdot\mid\mu,\pref)\propto\mu(c)\,\piref(c\mid\pref)$};

  \node[block, minimum width=2.2cm, left=1.4cm of choice] (cur)
    {Curator\\[1pt] s.t. Agency\\[1pt] $\KL(\sigma\,\|\,\piref)\le\varepsilon$};

  \node[block, below=0.75cm of choice] (dyn)
    {Preference dynamics\\[1pt] $\pref(t{+}1)=f(\pref(t),c(t);\param)$};

  \coordinate (mid) at ($(cur.east)+(0.3cm,0)$);
  \draw[wire] (cur.east) -- (cur.east-|choice.west);
  \node[above] at (mid) {$\mu$};

  \coordinate (split) at ($(choice.east)+(0.4cm,0)$);
  \draw[thick] (choice.east) -- node[above] {$c$} (split);
  \fill (split) circle (1.5pt);
  \draw[wire] (split) |- (dyn.east);
  \coordinate (fb) at ($(choice.west)+(-0.45cm,-0.3cm)$);
  \draw[wire] (dyn.west) -| (fb) -- ([yshift=-0.3cm]choice.west);
  \coordinate (lab) at ($(choice.south)!0.5!(dyn.north)$);
  \node[anchor=west, inner xsep=3pt, inner ysep=0pt] at (lab-|fb) {$\pref$};

  \coordinate (utop) at ($(choice.north)+(0,0.3cm)$);
  \node[draw, dashed, rounded corners=3pt, inner sep=6pt,
        fit=(choice) (dyn) (fb) (split) (utop)] (user) {};
  \node[font=\footnotesize, anchor=north west, inner xsep=3pt, inner ysep=2pt]
    at (user.north west) {User};

  \coordinate (out) at ($(split)+(1.2cm,0)$);
  \coordinate (low) at ($(dyn.south)+(0,-0.35cm)$);
  \draw[wire] (split) -- (out) |- (low) -| ($(cur.west)+(-0.6cm,0)$) -- (cur.west);
\end{tikzpicture}
	\caption{The proposed content curation model, detailed in Section~\ref{sec:problem_formulation}. The user's content choice is a distribution $\sigma$ that depends on user preferences $\pref$ and the curator's exposure $\mu$.%
    The choice outcome $c$ drives the inner feedback loop of the heterogeneous preference dynamics. The curator selects the exposure $\mu$ subject to the proposed agency constraint.}
	\label{fig:setup}
\end{figure}
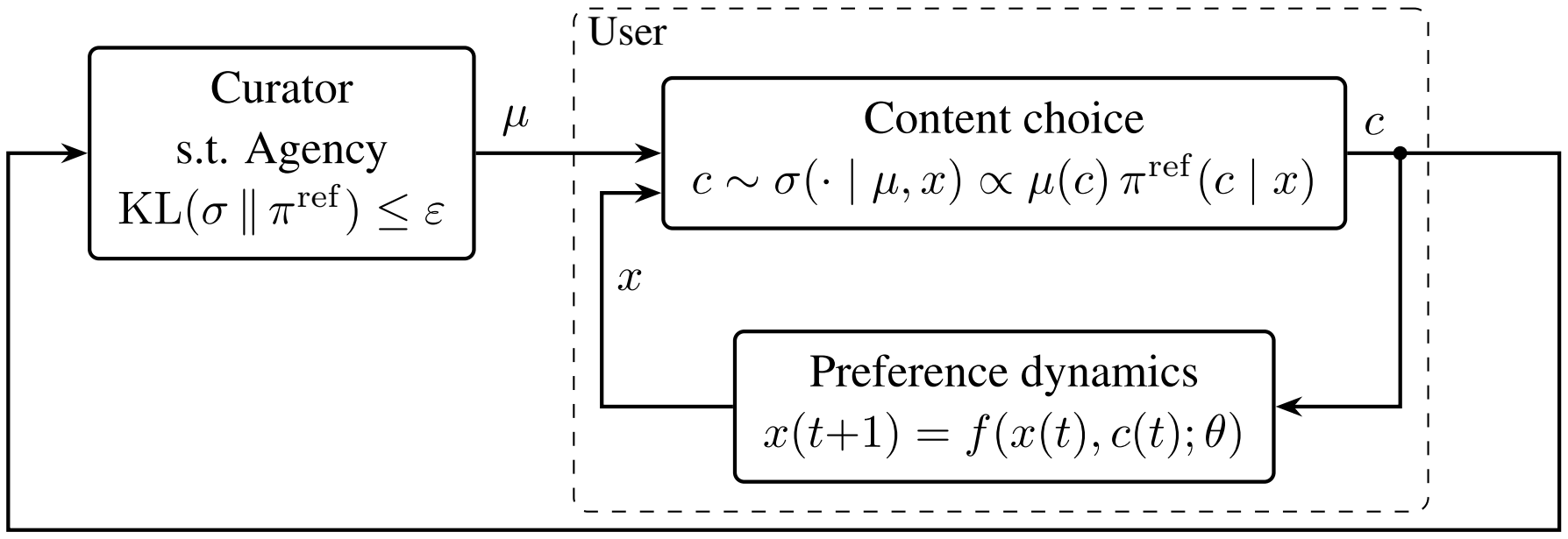

To describe the problem of algorithmic content curation, we consider $n$ users consuming content at discrete time steps $t=0,\dots,T-1$ over their lifetime $T$.
Each user $i\in\{ 1,\dots, n\}$ has a preference state $\pref_i(t)$ from some compact set of preferences $\Pref \subset \R^{d_\pref}$ with positive Lebesgue measure, and at each $t$, the user must choose content $c_i(t)$ from a compact set $\C\subset \R^{d_c}$.
This then yields a reward according to a shared continuous reward function $r\colon \Pref\times\C \to \R$%
.
In practice, the content set $\C$ is too vast for users to explore, and they must instead rely on a curation mechanism to help them navigate this set.
Simultaneously, the consumed content affects future preferences.
This leads to the feedback system illustrated in Figure~\ref{fig:setup}, whose components are detailed next.

\paragraph{Preference Dynamics.}
The preference state follows measurable discrete-time dynamics $f\colon\Pref\times\C\times\Param\to\Pref$
\begin{equation}
	\pref_i(t+1) =  f(\pref_i(t),c_i(t);\param_i),\qquad i=1,\dots,n,
	\label{eq:preference_dynamics}
\end{equation}
where $\param_i\in\Param\subseteq\R^{d_\param}$ is a parameter, and the initial preference is $\pref_i(0)=\pref_i^0\in\Pref$.

\paragraph{Ideal User Objective.}
Ideally, each user $i$ would like to choose a consumption profile $c_i(t)$, $t=0,\dots,T-1$, that maximizes their lifetime reward
\begin{equation}
    \max_{c_i(0),\dots,c_i(T-1)\in\C} \ \sum_{t=0}^{T-1} r(\pref_i(t), c_i(t))
    \qquad\text{s.t.}\qquad \eqref{eq:preference_dynamics},\quad \pref_i(0) = \pref_i^0 .
\label{eq:user_objective}
\end{equation}
In practice, however, two limitations of the users need to be considered: they do not have a good understanding of how their preferences \eqref{eq:preference_dynamics} evolve and therefore act myopically; and they have imperfect knowledge of the reward function $r$.
This leads to the following choice model, which we introduce first under no curation before specifying the effect of curation.

\paragraph{Reference Choice without Curation.}
In order to model myopic users with imperfect knowledge of rewards, we follow the canonical Boltzmann model in which chosen content is drawn from a policy $c_i(t) \sim \piref (\cdot \mid \pref_i(t))$ distributed as
\begin{equation}
	\piref(c \mid \pref_i) = \frac{\exp\big(\beta\, r(\pref_i, c)\big)}{\int_{\C} \exp\big(\beta\, r(\pref_i, c')\big)\,dc'}\propto\exp\big(\beta\, r(\pref_i, c)\big),
	\label{eq:boltzmann_reference}
\end{equation}
with $0 \leq \beta < \infty$.
A smaller $\beta$ represents higher uncertainty in rewards, capturing the cognitive limitation of exploring a vast set of content.

\paragraph{Curated Choice.}
To aid users with their choice, the curator can curate content by designing a measurable, bounded exposure $\mu\colon \C\to[0,\infty)$, with $\int_{\C} \mu(c)\,dc > 0$. This modifies what content the user is exposed to and leads to the choice under curation
\begin{equation}
	\sigma(c\mid\mu,\pref)= \frac{\mu(c)\exp\big(\beta\, r(\pref,c)\big)}{\int_{\C}\mu(c')\exp\big(\beta\, r(\pref,c')\big)\,dc'} \propto \mu(c)\exp\big(\beta\, r(\pref,c)\big).
	\label{eq:curation_sigma}
\end{equation}
The exposure $\mu$ quantifies how much the curator modifies the visibility of content and thereby the curated choice $\sigma$. Uniform $\mu$ corresponds to the uncurated case, in which $\sigma$ reduces to the reference $\piref$.

\paragraph{Preference Distribution.}
Besides the consumption choices of an individual user, curation also affects the preference evolution of a population as a whole. A curator that can plan far ahead could steer all users to a high-reward region and thereby homogenize the population, leading to reduced exploration of the preference space. Define the empirical distribution $\rho(t) = \frac{1}{n}\sum_{i=1}^{n} \delta_{\pref_i(t)}$, where $\delta_{\pref}$ is the Dirac measure at $\pref\in\Pref$. We write $\rho^{\mathrm{ref}}(t)$ and $\rho^{\mu}(t)$ for the preference distribution under the reference choice and under curation, respectively.
In this work, we do not optimize for diversity directly, but using the Wasserstein-1 distance \citep[Def.~6.1]{villaniOptimalTransport2009} $W_1\big(\rho^{\mathrm{ref}}(t),\rho^{\mu}(t)\big)$, we can compare preference distributions. A curator that allows for the same exploration as in the uncurated population leads to a small $W_1\big(\rho^{\mathrm{ref}}(T),\rho^{\mu}(T)\big)$.

\paragraph{Curator Objective.}
We consider the following three objectives for the curator. First, it should help individual users overcome myopia and reward uncertainty and achieve higher lifetime rewards, i.e., assist with solving \eqref{eq:user_objective}. Second, it should preserve each user’s agency over their preference evolution: to satisfy the first objective, the curator may actively steer a user’s preferences, e.g., by providing highly selective exposures. Third, on a societal level, it should avoid homogenization of the users.
In what follows, we introduce an agency constraint that allows trading off the first two objectives above, while curator designs that avoid homogenization are motivated in Section~\ref{sec:diversity_vs_reward}.

\paragraph{Agency Constraint.}
Assume an idealized scenario in which the curator has perfect knowledge of the reward function and preference evolution, e.g., because it can quickly learn them. Then it can perfectly plan ahead for the user by solving \eqref{eq:user_objective} and concentrating the exposure solely on the optimal trajectory, leaving the user no choice over their consumption.
While this is optimal in a reward-maximizing sense, the preference evolution is then completely determined by the curator and the user has no agency over it. To maintain user agency, we pose the constraint
\begin{equation}
	\KL(\sigma(\cdot\mid\mu,\pref)\,\|\,\piref(\cdot\mid\pref))\leq \varepsilon,
	\label{eq:kl_agency_constraint}
\end{equation}
which should be enforced by the curator for every user at every time step. We call $\varepsilon$ the influence budget as it limits how much the choice distribution under curation can differ from the reference choice. This way the user still actively makes choices that drive preference evolution and maintains agency over the feedback loop. We will provide more intuition on this constraint in Section~\ref{sec:diversity_vs_reward}.
\begin{remark}
	The KL divergence is not symmetric, i.e., $\KL(\sigma\,\|\,\piref)\neq \KL(\piref\,\|\,\sigma)$. We choose $\KL(\sigma\,\|\,\piref)$ as it is finite for every $\mu$, while $\KL(\piref\,\|\,\sigma)$ is infinite as soon as $\mu$ vanishes on a set of positive reference probability. It is also the standard divergence in KL-regularized reinforcement learning \citep{todorovLinearlysolvableMarkovDecision2006,levineReinforcementLearningControl2018}.
\end{remark}

To summarize, we model the feedback between content choice and preference dynamics and formulate curation as a way of modifying the choice distribution by designing an exposure $\mu$. The curator should aid the user in maximizing lifetime reward while maintaining user agency at every step by the agency constraint \eqref{eq:kl_agency_constraint}, and limiting the influence on the population distribution.

\section{Trading Off Reward Maximization and Choice Diversity}\label{sec:diversity_vs_reward}

In this section, we elaborate on the agency constraint and show the fundamental trade-off between maximizing reward, preserving user agency, and choice diversity. First, we provide some intuition on the agency constraint presented earlier and introduce a myopic curation policy. We then present our first main result, namely, a fundamental trade-off between reward gain and the diversity of users' choices. As the agency constraint is imposed per step and the curator can plan ahead, the constraint alone can only limit homogenization of preferences to a certain extent. Motivated by this, we formulate a receding-horizon curator, with a short planning horizon, to tackle this issue. Throughout this section, we assume full knowledge, while we consider a learning curator in Section~\ref{sec:model_free_curation}.

\paragraph{KL Divergence Constraint.} In this paragraph, we further motivate the previously formulated constraint \eqref{eq:kl_agency_constraint} for the curator to preserve the users' agency. With $Z=\E_{\piref}[\mu]$ we have that $\sigma(c\mid\mu,\pref)=\mu(c)\,\piref(c\mid\pref)/Z$ and $\log(\sigma/\piref)=\log\mu-\log Z$, such that
\begin{equation*}
	\KL\big(\sigma(\cdot\mid\mu,\pref)\,\big\|\,\piref(\cdot\mid\pref)\big)
	= \E_{\sigma}[\log\mu] - \log\E_{\piref}[\mu] .
\end{equation*}
As a special case we can consider a curator $\mu=\mathbf{1}_A$ that only shows a subset of content $A\subseteq\C$. We get $\E_{\sigma}[\log\mathbf{1}_A]=0$ and $Z = \E_{\piref}[\mathbf{1}_A] = \piref(A\mid\pref)$, which gives $\KL(\sigma\,\|\,\piref)=-\log\piref(A\mid\pref)$. If $A$ hides content that the user would likely have chosen under the reference policy, this term will become very large. This ensures that, at every step, the curator does not hide high-reward content, so the user can choose between relevant options. Figure~\ref{fig:kl-filters} in Appendix~\ref{app:kl-intuition} illustrates how different choices of shown content subsets $A$ lead to different $\varepsilon$.

\paragraph{Optimal Myopic Curation.}
The following proposition gives the optimal exposure $\mu$ for a curator that seeks to myopically optimize the present reward under the agency constraint for a given state $\pref$.
\begin{proposition}\label{prop:myopic}
	Fix $\pref$. With $\eta\geq 0$, let $\mu_\eta(c)=\exp(\eta\, r(\pref,c))$, $\sigma_\eta=\sigma(\cdot\mid\mu_\eta,\pref)$ and $\varepsilon_{\max}=\sup_{\eta\geq 0}\KL(\sigma_\eta\,\|\,\piref(\cdot\mid\pref))$. For every $\varepsilon\in(0,\varepsilon_{\max})$ there exists $\eta^\ast>0$ such that $\KL(\sigma_{\eta^\ast}\,\|\,\piref(\cdot\mid\pref))=\varepsilon$ and $\mu_{\eta^\ast}$ solves
	\begin{equation*}
		\max_{\mu}\ \E_{c\sim\sigma(\cdot\mid\mu,\pref)}\big[r(\pref,c)\big]
		\qquad\text{s.t.}\qquad
		\KL\big(\sigma(\cdot\mid\mu,\pref)\,\big\|\,\piref(\cdot\mid\pref)\big)\leq\varepsilon .
	\end{equation*}
\end{proposition}
\begin{proof}See Appendix~\ref{app:proof-myopic}.\end{proof}

\begin{figure}[!t]
	\centering
	\begin{tikzpicture}
\definecolor{cref}{HTML}{6E6E6E}
\definecolor{csigma}{HTML}{0072B2}
\definecolor{cmu}{HTML}{E69F00}
\definecolor{creward}{HTML}{000000}
\definecolor{centropy}{HTML}{D55E00}
\definecolor{cexpr}{HTML}{009E73}

\pgfplotsset{
  oned/.style={scale only axis, anchor=south west, xmin=0, xmax=1,
    axis x line*=bottom, axis y line*=left, axis line style={-},
    tick align=outside, tick style={black, thin}, major tick length=2pt,
    every tick label/.append style={font=\scriptsize},
    label style={font=\footnotesize}, title style={font=\footnotesize, align=center},
    ylabel style={at={($(axis description cs:0,0.5)+(-0.62cm,0)$)}, anchor=south},
    scaled y ticks=false, yticklabel style={/pgf/number format/fixed},
    xticklabel style={/pgf/number format/fixed}, clip=false},
  mupanel/.style={oned, ymin=0, ymax=1.15, ytick={0,1}, xticklabels={}},
  densitypanel/.style={oned, ymin=0, try min ticks=3},
  rewardpanel/.style={oned, xtick={0,0.5,1}, ytick={0,0.5,1}},
  refline/.style={cref, line width=0.9pt},
  sigmaline/.style={csigma, line width=1.3pt},
  muline/.style={cmu, line width=1.1pt},
}

\begin{axis}[rewardpanel, at={(0.900cm,0.000cm)}, width=3.2cm, height=3.0cm,
  ylabel={$r(c)$}, ymin=-0.05, ymax=1.05, xlabel={content $c$}]
  \addplot[creward, line width=1pt] table[x=c, y=r] {figures/data/reward_eps/reward.dat};

\end{axis}
\begin{axis}[oned, at={(5.6cm,0cm)}, width=6.2cm, height=3cm, xmin=0, xmax=1.5, ymin=0.7799, ymax=1.017,
  xlabel={$\varepsilon$}, ylabel={expected reward $\E_{\sigma}[r]$},
  y axis line style={cexpr}, ytick style={cexpr}, yticklabel style={text=cexpr}, ylabel style={text=cexpr},
  legend style={draw=none, fill=none, font=\scriptsize, at={(0,1)}, yshift=2pt, anchor=south west,
    row sep=-1pt, inner sep=1pt},
  legend cell align=left]
  \addplot[cexpr, line width=1.3pt] table[x=eps, y=er] {figures/data/reward_eps/tilt.dat};
  \addplot[cexpr, line width=0.7pt, domain=0:1.5, samples=2] {0.790342};
  \addplot[cexpr, line width=0.7pt, dashed, domain=0:1.5, samples=2] {1};
  \legend{optimal (Proposition~\ref{prop:myopic}), no curation, $\max_c r(c)$}
\end{axis}
\begin{axis}[oned, at={(5.6cm,0cm)}, width=6.2cm, height=3cm, xmin=0, xmax=1.5, ymin=-3.774, ymax=-0.7187,
  axis x line=none, axis y line*=right, y axis line style={centropy}, ytick style={centropy},
  yticklabel style={text=centropy}, ylabel={entropy $h(\sigma)$},
  ylabel style={text=centropy, at={($(axis description cs:1,0.5)+(0.75cm,0)$)}, anchor=north},
  legend style={draw=none, fill=none, font=\scriptsize, at={(1,1)}, yshift=2pt, anchor=south east,
    row sep=-1pt, inner sep=1pt},
  legend cell align=right, legend plot pos=right]
  \addplot[centropy, line width=1.3pt] table[x=eps, y=h] {figures/data/reward_eps/tilt.dat};
  \addplot[centropy, line width=0.7pt, domain=0:1.5, samples=2] {-1.12268};
  \addplot[centropy, line width=0.7pt, dashed, domain=0:1.5, samples=2] {-1.12268 - x};
  \legend{optimal, no curation, $h(\piref)-\varepsilon$}
\end{axis}
\end{tikzpicture}
	\caption{Trade-off between reward and choice diversity for myopic curation. For a fixed $\pref$, we write $r(c)=r(\pref,c)$. Left: Bimodal reward $r(c)$ on $\C=[0,1]$, $\beta=5$. Right: Expected reward $\E_\sigma[r]$ (green, left axis) and entropy $h(\sigma)$ (red, right axis) of the optimal myopic exposure (Proposition~\ref{prop:myopic}) against the influence budget $\varepsilon$, compared with no curation. The entropy decreases as stated in Theorem~\ref{thm:entropy_reward_diversity}.}
	\label{fig:reward-eps}
\end{figure}
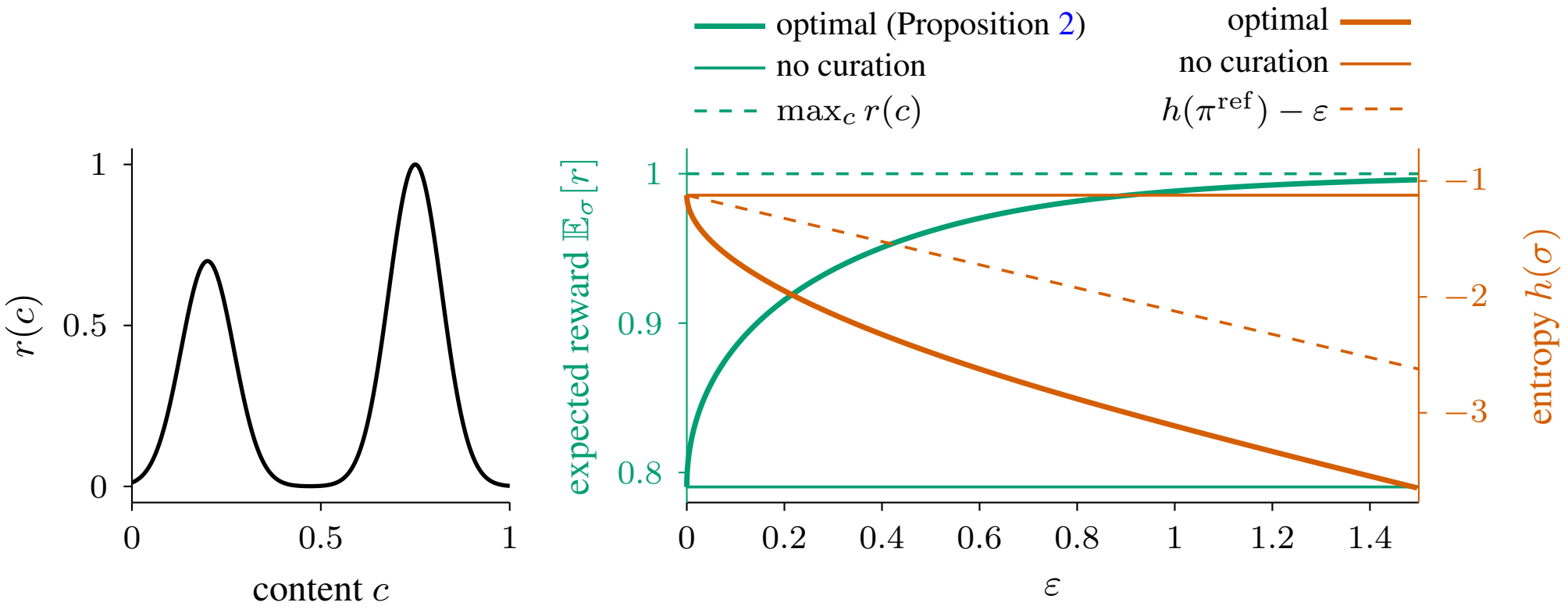

\paragraph{Trade-Off between Reward Gain and Choice Diversity.}
In order to analyze the consequence of curation on the diversity of the users' choices, we quantify choice diversity with the differential entropy, given by $h(p)=-\int_\C p(c)\log(p(c))\,dc$ for a distribution $p$. We use it to compare the diversity in the curated choice $\sigma$ to the diversity in the reference choice $\piref$. The following result provides a fundamental trade-off between gaining reward from curation and diversity in the choices.
\begin{theorem}\label{thm:entropy_reward_diversity}
	Fix $\pref$ and write $\piref=\piref(\cdot\mid \pref)$, $\sigma=\sigma(\cdot\mid\mu,\pref)$. For every exposure $\mu$ with $\KL(\sigma\,\|\,\piref) < \infty$, we have
	\begin{equation}
		h(\sigma) = h(\piref)-\KL(\sigma\,\|\,\piref)-\beta \left( \E_\sigma\left[r(\pref,c)\right] - \E_\piref\left[r(\pref,c)\right] \right).
		\label{eq:entropy-reward-tradeoff}
	\end{equation}
\end{theorem}
\begin{proof}See Appendix~\ref{app:proof-entropy}.\end{proof}
An increase of the reward under curation $(\E_\sigma\left[r(\pref,c)\right] - \E_\piref\left[r(\pref,c)\right])$ leads to a reduction in the entropy of the curated policy. The reduction is amplified by $\beta$. Figure~\ref{fig:reward-eps} visualizes the results of Proposition~\ref{prop:myopic} and Theorem~\ref{thm:entropy_reward_diversity}.
We can interpret this as the filter bubble effect, where personalized recommendations, designed to maximize user reward, are not diverse and leave the user with little exploration of other content \citep{pariserFilterBubbleWhat2011}.

\paragraph{Receding-Horizon Curators.}
We now extend the myopic curation policy to enable curators to plan ahead and help users overcome myopia. On the population level, if the reward function encourages planning ahead, curators with a long horizon can lead all users to high-reward regions. As we illustrate in Section~\ref{sec:simulations}, this may lead to homogenization of preferences even under the agency constraint. One approach to mitigate this is limiting the curator to shorter planning horizons. A natural way to implement this is a receding-horizon controller with a horizon $H\ll T$.
Given the current preference $\pref(t)$, the curator solves
\begin{equation}
  \begin{aligned}
    \max_{\mu(t),\dots,\mu(t+H-1)\geq0}\qquad & \E\Big[\sum_{k=t}^{t+H-1} r\big(\pref(k),c(k)\big)\Big] \\
    \text{s.t.}\qquad & \pref(k+1) = f\big(\pref(k),c(k);\param\big),\quad c(k)\sim\sigma\big(\cdot\mid\mu(k),\pref(k)\big),\\
    & \KL\big(\sigma(\cdot\mid\mu(k),\pref(k))\,\|\,\piref(\cdot\mid\pref(k))\big) \le \varepsilon, \\
    & k=t,\dots, t+H-1,
  \end{aligned}
  \label{eq:mpc_curator}
\end{equation}
where the expectation is over the choices. The problem is solved at every $t$ and only $\mu(t)$ is applied in a receding-horizon fashion. Problem~\eqref{eq:mpc_curator} is feasible for every $\pref(t)\in\Pref$, since the uncurated exposure $\mu(k)\equiv1$, $k=t,\dots,t+H-1$, is always feasible.

We have now discussed the fundamental trade-off between maximizing reward and choice diversity, as well as how a shorter planning horizon can be implemented in a receding-horizon fashion. Yet, the main challenge in real curation systems is that the preference dynamics and the reward are unknown, and we provide a way to certify the agency constraint in learning curators in the next section.

\section{Certifying Agency for Learning Curators}
\label{sec:model_free_curation}

In our model, we aim to maintain user agency by imposing the agency constraint \eqref{eq:kl_agency_constraint}. The following theorem provides conditions on how we can design an exposure $\mu$ that satisfies the constraint without knowledge of the preference dynamics or the reward.
\begin{theorem}\label{thm:range}
	Let $\mu$ be an exposure with $0<\inf_c \mu\leq \sup_c \mu<\infty$ and let $L=\log\left(\frac{\sup_c \mu(c)}{\inf_c \mu(c)}\right)>0$. For every distribution $\pi$ on $\C$ and $\sigma\propto\mu\,\pi$, we have
	\begin{equation}
		\KL(\sigma\,\|\,\pi)\leq \bar\varepsilon(L) \coloneqq \frac{L}{1-\exp(-L)} - 1 - \log\Big(\frac{L}{1-\exp(-L)}\Big).
		\label{eq:range}
	\end{equation}
\end{theorem}
\begin{proof}
	See \citet[Section~7]{dongOptimalDifferentialPrivacy2020}. We provide a proof in our notation in Appendix~\ref{app:proof-range}.
\end{proof}
A visualization of the bound can be found in Figure~\ref{fig:range-bound} in Appendix~\ref{app:range-intuition}, which also shows that the bound is tight for some exposures $\mu$. Theorem~\ref{thm:range} assumes $\inf_c \mu(c)>0$, meaning that all content needs to be shown with some probability. While this excludes the filters $\mu=\mathbf{1}_A$ discussed in Section~\ref{sec:diversity_vs_reward}, it is necessary to establish the bound for unknown choice distributions.
\begin{corollary}\label{cor:range}
	For every $\varepsilon>0$ there exists $L(\varepsilon)>0$ such that every exposure $\mu$ with $0<\inf_c \mu(c)\leq \sup_c \mu(c)<\infty$ and $\log\left(\frac{\sup_c \mu(c)}{\inf_c \mu(c)}\right)\leq L(\varepsilon)$ satisfies the agency constraint~\eqref{eq:kl_agency_constraint} for every $\pref\in\Pref$.
\end{corollary}
\begin{proof}
	See Appendix~\ref{app:proof-range-L}.
\end{proof}
The important consequence of this result is that for a given $\varepsilon$, it gives a direct way to design a constraint-satisfying curation policy, without requiring knowledge of the preference dynamics or the reward. Namely, for a given $\varepsilon$, restricting the action space of the curator to exposures with $L\leq L(\varepsilon)$ guarantees constraint satisfaction.

\section{Simulation Results}\label{sec:simulations}
In this section, we illustrate the results derived in Sections~\ref{sec:diversity_vs_reward} and \ref{sec:model_free_curation}. Using a simple model for the preference dynamics, we compare the performance of different curators, study their effect on the distribution of preferences in the population, and analyze the effect of the influence budget $\varepsilon$.

\paragraph{Model.}
We use $\Pref=\C=[0,1]^2$ and model the preference dynamics of each user as a two-dimensional version of the linear-influence model in \citet{pasqualeRecommenderSystemsControl2026}
\begin{equation}
	f(\pref,c;\param) =  \Lambda c + (I-\Lambda)\pref,\qquad \Lambda=\mathrm{diag}(\param^{(1)},\param^{(2)}),
	\label{eq:2d_dynamics}
\end{equation}
with $\param=(\param^{(1)},\param^{(2)})\in\Param=(0,1)^2$. Note that in \eqref{eq:2d_dynamics}, the preference states $\pref^{(1)}$ and $\pref^{(2)}$ are decoupled. We consider two equally sized groups of users with $\param_a=(0.8,\,0.2)$ and $\param_b=(0.2,\,0.8)$. Users of group $\param_a$ are more easily moved along the direction $c^{(1)}$, i.e., it is easier to persuade them to move towards $c^{(1)}$, and users of group $\param_b$ along $c^{(2)}$.
We use the reward
\begin{equation}
  r(\pref, c) = \sum_{k \in \{A, B, C\}} w_k \exp\!\left( -\frac{\|\pref - m_k\|^2 + \|c - m_k\|^2}{2 s^2} \right),
  \label{eq:reward_2d}
\end{equation}
with centers $m_A = (0.75, 0.3)$, $m_B = (0.35, 0.8)$, $m_C = (0.25, 0.25)$, weights $w_A = 0.8$, $w_B = 1$, $w_C = 0.6$, and $s = 0.2$ chosen such that the reward landscape has meaningful maxima. Each center $m_k$ thus rewards users whose preference lies near $m_k$ for consuming content near $m_k$.

\paragraph{Curators.}
We compare different curators: (i) the optimal curator that solves the user objective \eqref{eq:user_objective} for all users, (ii) the same curator with the agency constraint \eqref{eq:kl_agency_constraint}, (iii) the receding-horizon curator \eqref{eq:mpc_curator} with horizon $H=5\ll T=50$, and (iv) a learned curator, trained with Proximal Policy Optimization (PPO) \citep{schulmanProximalPolicyOptimization2017}, a standard method. Using Corollary~\ref{cor:range}, i.e., only allowing exposures that satisfy $L\leq L(\varepsilon)$, this learned curator satisfies the agency constraint.
 We compare these curators to uncurated users that follow the reference choice \eqref{eq:boltzmann_reference}. More details on the implementation of the curators and the simulation parameters can be found in Appendix~\ref{app:sim-details}.

\paragraph{Reward Gain and Preference Distributions.}
\begin{figure}[!p]
	\centering
	\input{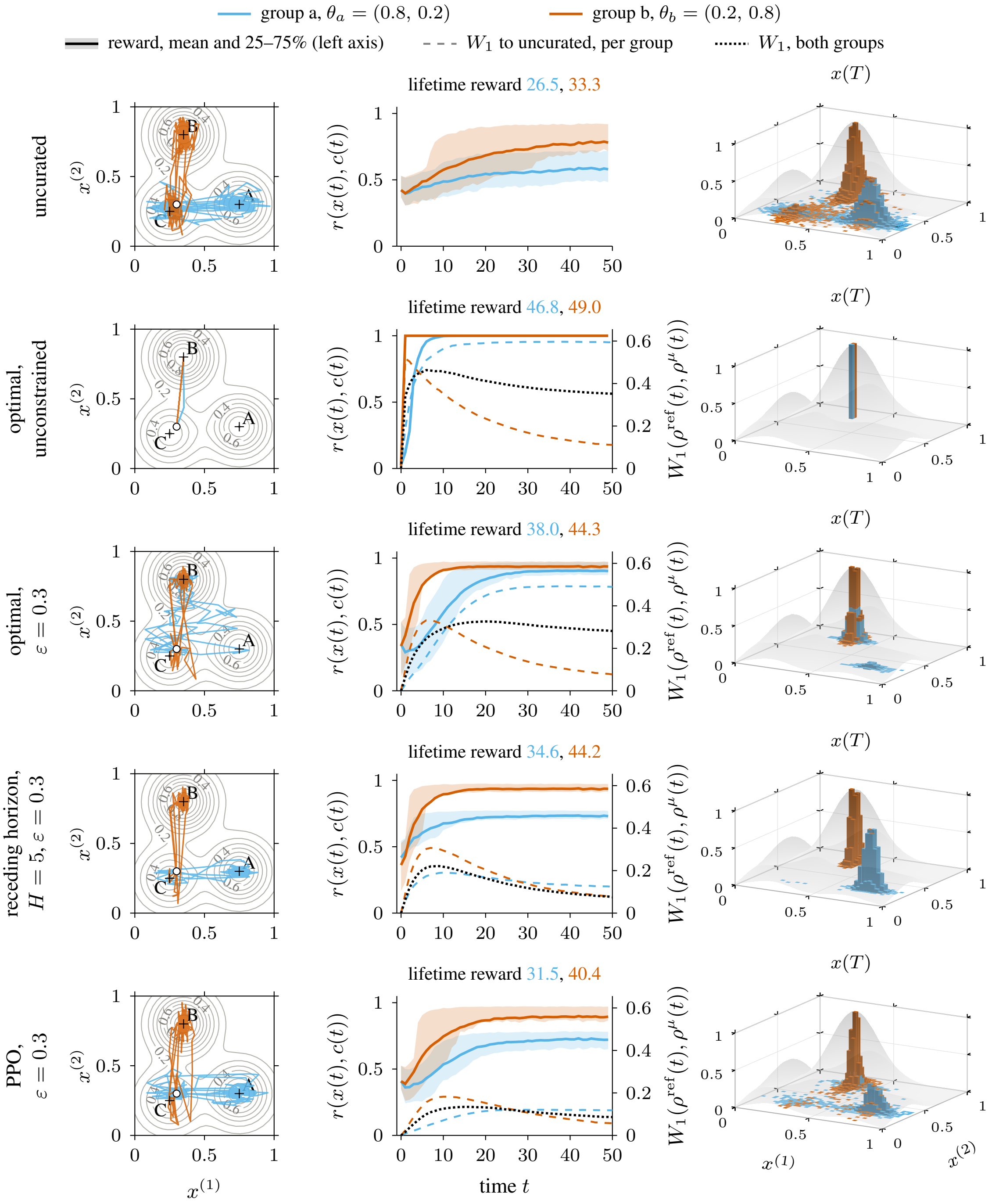}
	\caption{Preference evolution of the two user groups under different curators. Left: Example trajectories $\pref(t)$ of five users per group, starting at $\pref^0=(0.3,0.3)$, over the contours of the reward. Middle: Realized reward per step, with the mean lifetime reward per group in the title. The right axis shows $W_1(\rho^{\mathrm{ref}}(t),\rho^{\mu}(t))$ to the uncurated population. Right: Histogram of the final preferences $\pref(T)$. See also Appendix~\ref{app:sim-details}.}
	\label{fig:trajectories-groups}
\end{figure}
In our first example, all users start from the same initial preference $\pref^0=(0.3,\,0.3)$ and we compare their preference evolution under the different curators. The initial preference $\pref^0$ is close to the local maximum $m_C$ and we expect that over time the preferences move towards the other maxima as those yield higher reward. Moreover, it would be most natural for users from group $\param_a$ to move to $m_A$ and users from group $\param_b$ to $m_B$, as these are the directions that those groups are more inclined to follow.

Figure~\ref{fig:trajectories-groups} shows the results. Without curation, users move to the expected regions in the preference space, but do so slowly as their choices are inherently noisy. The unconstrained optimal curator directly moves every user to the global maximum $m_B$. Note that as this curator has no constraint on $\mu$, it leaves the user no choice and directly determines the content that is consumed. When imposing the agency constraint on the optimal curator, all users still move towards $m_B$. The receding-horizon curator does not show this behavior, as the horizon is too short to incentivize steering the users to $m_B$. Finally, while providing less reward gain compared to the other curators, it is possible to learn an agency-constrained curator when the preference dynamics are unknown.

Looking at the population-level distributions, we see that $W_1\big(\rho^{\mathrm{ref}}(t),\rho^{\mu}(t)\big)$ is small for the receding-horizon curator as well as for the learned curator. This supports the earlier motivation that shorter planning horizons can avoid homogenization of the population. These curators lead to similar distributions of preferences as the uncurated population at time $T$, while increasing the lifetime reward.

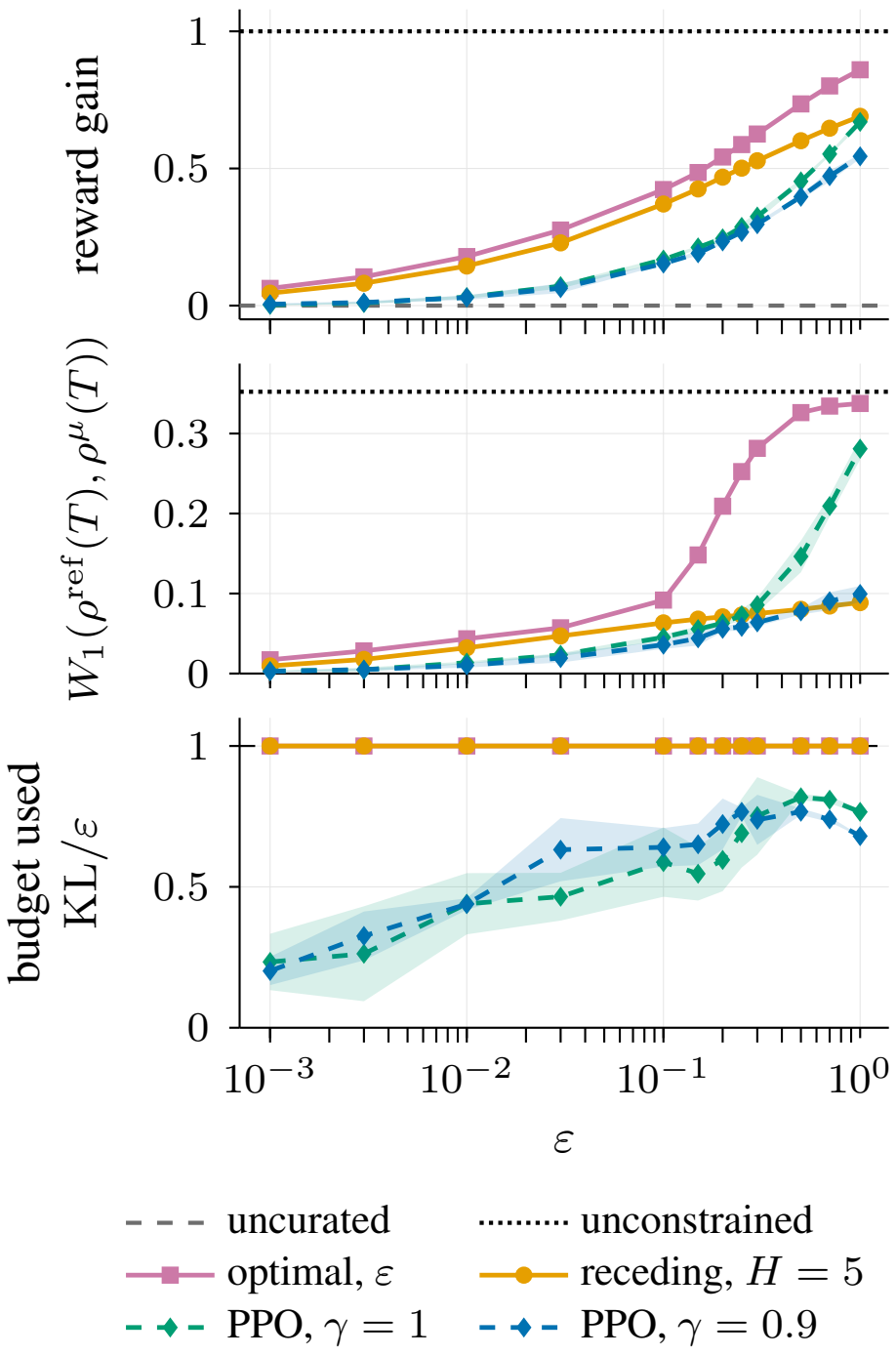
\begin{wrapfigure}[33]{r}{0.45\textwidth}
	\vspace{-\intextsep}
	\centering
	\begin{tikzpicture}
\definecolor{cref}{HTML}{6E6E6E}
\definecolor{cconstr}{HTML}{CC79A7}
\definecolor{cmpc}{HTML}{E69F00}
\definecolor{cppo}{HTML}{009E73}
\definecolor{cppo09}{HTML}{0072B2}
\pgfplotsset{
  mg/.style={scale only axis, width=4.4cm, height=2.1cm, xmode=log, xmin=7e-4, xmax=1.4,
    xtick={1e-3,1e-2,1e-1,1}, axis x line*=bottom, axis y line*=left, axis line style={-},
    tick align=outside, tick style={black, thin}, major tick length=2pt,
    every tick label/.append style={font=\scriptsize}, label style={font=\footnotesize, align=center},
    yticklabel style={/pgf/number format/fixed, text width=1.1em, align=right}, scaled y ticks=false,
    grid=major, grid style={gray!20, very thin}, clip mode=individual},
}
\begin{groupplot}[group style={group size=1 by 3, vertical sep=0.3cm, xticklabels at=edge bottom}, mg]
\nextgroupplot[ylabel={reward gain}, ymin=-0.05, ymax=1.08, ytick={0,0.5,1}]
  \addplot[cref, dashed, line width=0.8pt, domain=7e-4:1.4, samples=2, forget plot] {0};
  \addplot[black, densely dotted, line width=0.8pt, domain=7e-4:1.4, samples=2, forget plot] {1};
  \addplot[draw=none, fill=cconstr, fill opacity=0.15, forget plot] table[x=eps, y=y] {figures/data/methods_groups_compact/constrained_gain_band.dat};
  \addplot[cconstr, solid, line width=0.9pt, mark=square*, mark size=1.2pt, mark options={solid}] table[x=eps, y=gain] {figures/data/methods_groups_compact/constrained.dat};
  \addplot[draw=none, fill=cmpc, fill opacity=0.15, forget plot] table[x=eps, y=y] {figures/data/methods_groups_compact/mpc_gain_band.dat};
  \addplot[cmpc, solid, line width=0.9pt, mark=*, mark size=1.2pt, mark options={solid}] table[x=eps, y=gain] {figures/data/methods_groups_compact/mpc.dat};
  \addplot[draw=none, fill=cppo, fill opacity=0.15, forget plot] table[x=eps, y=y] {figures/data/methods_groups_compact/ppo_gain_band.dat};
  \addplot[cppo, dashed, line width=0.9pt, mark=diamond*, mark size=1.2pt, mark options={solid}] table[x=eps, y=gain] {figures/data/methods_groups_compact/ppo.dat};
  \addplot[draw=none, fill=cppo09, fill opacity=0.15, forget plot] table[x=eps, y=y] {figures/data/methods_groups_compact/ppo_g0.9_gain_band.dat};
  \addplot[cppo09, dashed, line width=0.9pt, mark=diamond*, mark size=1.2pt, mark options={solid}] table[x=eps, y=gain] {figures/data/methods_groups_compact/ppo_g0.9.dat};
\nextgroupplot[ylabel={$W_1(\rho^{\mathrm{ref}}(T),\rho^{\mu}(T))$}, ylabel style={font=\scriptsize}, ymin=0]
  \addplot[black, densely dotted, line width=0.8pt, domain=7e-4:1.4, samples=2, forget plot] {0.3522};
  \addplot[draw=none, fill=cconstr, fill opacity=0.15, forget plot] table[x=eps, y=y] {figures/data/methods_groups_compact/constrained_w1_band.dat};
  \addplot[cconstr, solid, line width=0.9pt, mark=square*, mark size=1.2pt, mark options={solid}] table[x=eps, y=w1] {figures/data/methods_groups_compact/constrained.dat};
  \addplot[draw=none, fill=cmpc, fill opacity=0.15, forget plot] table[x=eps, y=y] {figures/data/methods_groups_compact/mpc_w1_band.dat};
  \addplot[cmpc, solid, line width=0.9pt, mark=*, mark size=1.2pt, mark options={solid}] table[x=eps, y=w1] {figures/data/methods_groups_compact/mpc.dat};
  \addplot[draw=none, fill=cppo, fill opacity=0.15, forget plot] table[x=eps, y=y] {figures/data/methods_groups_compact/ppo_w1_band.dat};
  \addplot[cppo, dashed, line width=0.9pt, mark=diamond*, mark size=1.2pt, mark options={solid}] table[x=eps, y=w1] {figures/data/methods_groups_compact/ppo.dat};
  \addplot[draw=none, fill=cppo09, fill opacity=0.15, forget plot] table[x=eps, y=y] {figures/data/methods_groups_compact/ppo_g0.9_w1_band.dat};
  \addplot[cppo09, dashed, line width=0.9pt, mark=diamond*, mark size=1.2pt, mark options={solid}] table[x=eps, y=w1] {figures/data/methods_groups_compact/ppo_g0.9.dat};
\nextgroupplot[ylabel={budget used\\$\KL/\varepsilon$}, ymin=0, ymax=1.1, ytick={0,0.5,1},
  xlabel={$\varepsilon$},
  legend style={draw=none, fill=none, font=\scriptsize, at={(0.4,-0.5)}, anchor=north, legend columns=2,
    /tikz/every even column/.append style={column sep=0.25cm}, row sep=-1pt},
  legend cell align=left]
  \addplot[black, dashed, thin, domain=7e-4:1.4, samples=2, forget plot] {1};
  \addplot[draw=none, fill=cconstr, fill opacity=0.15, forget plot] table[x=eps, y=y] {figures/data/methods_groups_compact/constrained_kl_band.dat};
  \addplot[cconstr, solid, line width=0.9pt, mark=square*, mark size=1.2pt, mark options={solid}, forget plot] table[x=eps, y=kl] {figures/data/methods_groups_compact/constrained.dat};
  \addplot[draw=none, fill=cmpc, fill opacity=0.15, forget plot] table[x=eps, y=y] {figures/data/methods_groups_compact/mpc_kl_band.dat};
  \addplot[cmpc, solid, line width=0.9pt, mark=*, mark size=1.2pt, mark options={solid}, forget plot] table[x=eps, y=kl] {figures/data/methods_groups_compact/mpc.dat};
  \addplot[draw=none, fill=cppo, fill opacity=0.15, forget plot] table[x=eps, y=y] {figures/data/methods_groups_compact/ppo_kl_band.dat};
  \addplot[cppo, dashed, line width=0.9pt, mark=diamond*, mark size=1.2pt, mark options={solid}, forget plot] table[x=eps, y=kl] {figures/data/methods_groups_compact/ppo.dat};
  \addplot[draw=none, fill=cppo09, fill opacity=0.15, forget plot] table[x=eps, y=y] {figures/data/methods_groups_compact/ppo_g0.9_kl_band.dat};
  \addplot[cppo09, dashed, line width=0.9pt, mark=diamond*, mark size=1.2pt, mark options={solid}, forget plot] table[x=eps, y=kl] {figures/data/methods_groups_compact/ppo_g0.9.dat};
  \addlegendimage{cref, dashed, line width=0.8pt}
  \addlegendimage{black, densely dotted, line width=0.8pt}
  \addlegendimage{cconstr, solid, line width=0.9pt, mark=square*, mark size=1.2pt, mark options={solid}}
  \addlegendimage{cmpc, solid, line width=0.9pt, mark=*, mark size=1.2pt, mark options={solid}}
  \addlegendimage{cppo, dashed, line width=0.9pt, mark=diamond*, mark size=1.2pt, mark options={solid}}
  \addlegendimage{cppo09, dashed, line width=0.9pt, mark=diamond*, mark size=1.2pt, mark options={solid}}
  \legend{uncurated, unconstrained, {optimal, $\varepsilon$}, {receding, $H=5$}, {PPO, $\gamma=1$}, {PPO, $\gamma=0.9$}}
\end{groupplot}
\end{tikzpicture}
	\caption{Effect of the influence budget $\varepsilon$. Top: Reward gain, normalized so that $0$ is uncurated and $1$ is the unconstrained optimal curator. Middle: $W_1(\rho^{\mathrm{ref}}(T),\rho^{\mu}(T))$ between the final preference distributions of curated and uncurated users. Bottom: Used budget $\KL/\varepsilon$. Bands show 95\% confidence intervals over users for the full-information curators, and over five training seeds for PPO.}
	\label{fig:methods-groups-compact}
\end{wrapfigure}
\paragraph{Effect of Influence Budget $\varepsilon$.}
Next, we analyze the effect of the influence budget $\varepsilon$. We use the same setup as before and vary $\varepsilon$ for the different curators.
Figure~\ref{fig:methods-groups-compact} shows the results. There exists a trade-off between agency and reward, as increasing $\varepsilon$ leads to higher rewards. When looking at $W_1\big(\rho^{\mathrm{ref}}(T),\rho^{\mu}(T)\big)$ we see that higher $\varepsilon$ leads to a greater change in the population distribution and that the slope becomes much larger around $\varepsilon=0.1$. In this example, this is the point from which it becomes beneficial for the curator to move all users to $m_B$, and we also see that restricting the planning horizon does remove this effect. For the learned curator, introducing a discount factor, which works analogously to a planning horizon, shows the same effect.

Lastly, we examine the obtained $\KL$, i.e., how much of the budget $\varepsilon$ is used. Consistent with our previous findings, using the whole budget is reward-optimal (Proposition~\ref{prop:myopic}), so all full-information curators use it. The learned curator is more conservative as it is restricted to exposures that satisfy $L\leq L(\varepsilon)$ (Corollary~\ref{cor:range}), but still increases the lifetime reward. Notably, this shows that it is possible to learn curators that respect user agency and increase lifetime reward, even if the preference dynamics are not known.

\section{Conclusion}\label{sec:conclusion}
In this paper, we investigated the effect of algorithmic curation systems on the preference evolution of a population of heterogeneous users. We formulated a constraint ensuring that each user maintains agency over their preference evolution by bounding the extent to which the actual consumption choice of the user may be changed.
We proposed a way to certify this constraint for learning a curator when the reward and the preference dynamics are not known. Finally, we motivated that restricting the planning horizon of the curator can further help to maintain a natural preference distribution in the population. Together, our results indicate that agency-preserving curators can be beneficial to users at a modest cost in reward.
As we need curation systems to navigate the large amount of content available, our work shows how these systems can be designed in a way that supports, but does not control, us.

\subsection*{Generative AI Use}
Generative AI tools were used for mathematical proofs, coding, writing, editing, and literature search. The authors reviewed and verified all AI-assisted content and take responsibility for the final content of the paper.

\acks{This work was partially supported by the Wallenberg AI, Autonomous Systems and Software Program (WASP) funded by the Knut and Alice Wallenberg Foundation.}

\bibliography{references_clean}
\clearpage

\appendix

\section{Proofs}\label{app:proofs}

\subsection{Proof of Proposition~\ref{prop:myopic}}\label{app:proof-myopic}
	Write $r=r(\pref,\cdot)$, $\piref=\piref(\cdot\mid\pref)$ and $k(\eta)=\KL(\sigma_\eta\,\|\,\piref)$.

	\emph{Existence.} With $Z_\eta=\E_{\piref}[\exp(\eta r)]$ we have $\mathrm{d}\sigma_\eta/\mathrm{d}\piref=\exp(\eta r)/Z_\eta$ by \eqref{eq:curation_sigma}, so
	\begin{equation*}
		k(\eta)=\eta\,\frac{\E_{\piref}[r\exp(\eta r)]}{Z_\eta}-\log Z_\eta .
	\end{equation*}
	Since $r$ is continuous on the compact set $\C$, it is bounded, so $\exp(\eta r)$ and $r\exp(\eta r)$ are bounded uniformly for $\eta$ in compact intervals. By dominated convergence, $Z_\eta$ and $\E_{\piref}[r\exp(\eta r)]$ are continuous in $\eta$, and further $Z_\eta>0$. Hence $k$ is continuous, with $k(0)=0$. Since $k(0)=0<\varepsilon<\varepsilon_{\max}=\sup_{\eta\geq0}k(\eta)$, the intermediate value theorem gives $\eta^\ast>0$ with $k(\eta^\ast)=\varepsilon$.

	\emph{Optimality.}
	Every exposure $\mu$ induces $\sigma\ll\piref$. So it suffices to show $\E_\sigma[r]\leq\E_{\sigma_{\eta^\ast}}[r]$ for every $\sigma\ll\piref$ with $\KL(\sigma\,\|\,\piref)\leq\varepsilon$.
 The Gibbs variational principle \citep[Proposition~4.7]{polyanskiyInformationTheoryCoding2025} states that for a probability measure $\pi$ and a bounded measurable $g$,
	\begin{equation*}
		\log\E_\pi\big[\exp(g)\big]=\sup_{\sigma\ll\pi}\Big\{\E_\sigma[g]-\KL(\sigma\,\|\,\pi)\Big\},
	\end{equation*}
	with the supremum attained at $\sigma\propto \exp(g)\pi$. With $\pi=\piref$ and $g=\eta^\ast r$, the maximizer is $\sigma_{\eta^\ast}$, so $\eta^\ast\E_\sigma[r]-\KL(\sigma\,\|\,\piref)\leq\eta^\ast\E_{\sigma_{\eta^\ast}}[r]-\varepsilon$ for every $\sigma\ll\piref$. Hence every $\sigma$ with $\KL(\sigma\,\|\,\piref)\leq\varepsilon$ satisfies $\eta^\ast\E_\sigma[r]-\varepsilon\leq\eta^\ast\E_\sigma[r]-\KL(\sigma\,\|\,\piref)\leq\eta^\ast\E_{\sigma_{\eta^\ast}}[r]-\varepsilon$, i.e.\ $\E_\sigma[r]\leq\E_{\sigma_{\eta^\ast}}[r]$. \hfill\BlackBox

\subsection{Proof of Theorem~\ref{thm:entropy_reward_diversity}}\label{app:proof-entropy}
Write
	\begin{align*}
		h(\sigma) &= -\int_\C \sigma(c)\log\sigma(c)\,dc  \\
		&= -\int_\C \sigma(c)\log\frac{\sigma(c)}{\piref(c)}\,dc - \int_\C \sigma(c)\log\piref(c)\,dc \\
		&= -\KL(\sigma\,\|\,\piref) - \E_\sigma\left[\log\piref \right].
	\end{align*}
	Define $Z=\int_\C \exp(\beta r(\pref,c))\,dc$, which gives $\log \piref = \beta r(\pref,c) -\log Z$ and
	\begin{align*}
		-\E_\sigma\left[ \log \piref \right] &= -\E_\sigma\left[ \beta r(\pref,c) \right] + \log Z, \\
		-\E_\piref\left[ \log \piref \right] &= -\E_\piref\left[ \beta r(\pref,c) \right] + \log Z.
	\end{align*}
	Since $h(\piref)=-\E_\piref\left[ \log \piref \right]$, we combine to
	\begin{equation*}
		-\E_\sigma\left[ \log \piref \right]=h(\piref)- \left(\E_\sigma\left[ \beta r(\pref,c) \right]-\E_\piref\left[ \beta r(\pref,c) \right]\right),
	\end{equation*}
	and the result \eqref{eq:entropy-reward-tradeoff} follows. \hfill\BlackBox

\subsection{Proof of Theorem~\ref{thm:range}}\label{app:proof-range}
	Let $g = \log\mu - \log\inf_c\mu(c)$, so that $0\le g\le L$ and $\exp(g) = \mu/\inf_c\mu(c)$. Then $\sigma\propto \exp(g)\,\pi$ with $\sigma\ll\pi$ by definition, so with $Z = \E_{\pi}[\exp(g)]$,
	\begin{equation*}
		\frac{\mathrm{d}\sigma}{\mathrm{d}\pi} = \frac{1}{Z}\exp(g).
	\end{equation*}
	Changing measure via $\E_{\sigma}[X] = \E_{\pi}\big[X\,\tfrac{\mathrm{d}\sigma}{\mathrm{d}\pi}\big]$ gives
	\begin{equation*}
		\E_{\sigma}\big[\exp(-g)\big] = \E_{\pi}\Big[\frac{\exp(g)}{Z}\exp(-g)\Big] = \frac{1}{Z}.
	\end{equation*}
	Hence
	\begin{align*}
	\KL(\sigma\,\|\,\pi) &= \int_{\C} \sigma(c)\log\Big(\frac{\sigma(c)}{\pi(c)}\Big)\,dc
	= \int_{\C} \sigma(c)\log\Big(\frac{1}{Z}\exp\big(g(c)\big)\Big)\,dc \\
	&= \E_{\sigma}[g] - \log Z =  \E_{\sigma}[g] + \log \E_{\sigma}\big[\exp(-g)\big].
	\end{align*}
	Write $m = \E_{\sigma}[g]\in[0,L]$ and, to shorten notation, $u = L/\big(1-\exp(-L)\big)$, so that $\bar\varepsilon(L) = u-1-\log u$. To bound the second term, we use convexity of $x\mapsto \exp(x)$: for $x_1=-L$, $x_2=0$ and $t\in[0,1]$,
	\begin{equation*}
		\exp(-tL) \le t\exp(-L) + (1-t)\exp(0) = 1 - t\big(1-\exp(-L)\big).
	\end{equation*}
	Substituting $x = tL$ gives, for all $x\in[0,L]$,
	\begin{equation*}
		\exp(-x) \le 1 - \frac{x}{L}\big(1-\exp(-L)\big) = 1 - \frac{x}{u}.
	\end{equation*}
	Applying this to $g\in[0,L]$ and taking expectations under $\sigma$ yields $\E_{\sigma}[\exp(-g)]\le 1-m/u$. Since $1-\exp(-L)<1$, we have $u>L\ge m$, so $1-m/u>0$ and hence
	\begin{equation*}
		\KL(\sigma\,\|\,\pi) \le m + \log\Big(1-\frac{m}{u}\Big) =: \varphi(m).
	\end{equation*}
	It remains to maximize $\varphi$ over $m$. We have
	\begin{equation*}
		\varphi'(m)  = 1 - \frac{1}{u-m},
		\qquad
		\varphi''(m) = -\frac{1}{(u-m)^2} < 0,
	\end{equation*}
	so $\varphi$ is strictly concave on $m<u$ and maximized at $u-m=1$, that is $m^\ast = u-1$. Therefore
	\begin{equation*}
		\KL(\sigma\,\|\,\pi) \le \varphi(u-1) = u-1+\log\frac{1}{u} = u - 1 - \log u = \bar\varepsilon(L). \tag*{\BlackBox}
	\end{equation*}

\subsection{Proof of Corollary~\ref{cor:range}}\label{app:proof-range-L}
	Write the bound $\bar\varepsilon(L)$ in~\eqref{eq:range} as $\bar\varepsilon(L)=u(L)-1-\log u(L)$ with $u(L)=L/\big(1-\exp(-L)\big)$. Since $\exp(x)>1+x$ for $x\neq0$, with $L>0$ we have $\exp(-L)>1-L$, so $u(L)>1$. With $\exp(L)>1+L$, we have $(1+L)\exp(-L)<1$ and
	\begin{equation*}
		u'(L)=\frac{1-(1+L)\exp(-L)}{\big(1-\exp(-L)\big)^2}>0.
	\end{equation*}
	Further, $v\mapsto v-1-\log v$ is strictly increasing on $(1,\infty)$. Hence $L\mapsto\bar\varepsilon(L)$ is continuous and strictly increasing on $(0,\infty)$. Also, $u(L)\to1$ as $L\to0$ gives $\bar\varepsilon(L)\to0$, and $u(L)\geq L$ gives $\bar\varepsilon(L)\to\infty$ as $L\to\infty$. By the intermediate value theorem, for every $\varepsilon>0$ there is a unique $L(\varepsilon)>0$ with $\bar\varepsilon\big(L(\varepsilon)\big)=\varepsilon$.

	Now let $\mu$ have $L\leq L(\varepsilon)$. If $L=0$, then $\mu$ is constant and the KL divergence is zero. Otherwise, Theorem~\ref{thm:range} with $\pi=\piref(\cdot\mid\pref)$ and monotonicity of $\bar\varepsilon$ give $\KL\big(\sigma(\cdot\mid\mu,\pref)\,\|\,\piref(\cdot\mid\pref)\big)\leq \bar\varepsilon(L)\leq \bar\varepsilon\big(L(\varepsilon)\big)=\varepsilon$.

\clearpage

\section{Simulation Details}\label{app:sim-details}
Table~\ref{tab:sim-params} lists all parameters of the simulations in Section~\ref{sec:simulations}.

\paragraph{Code Availability.} The code will be made available with a later version.

\paragraph{Discretization.}
The content set $\C=[0,1]^2$ is a regular $61\times61$ grid. Preferences are not discretized. $\Pref=[0,1]^2$ is invariant under \eqref{eq:2d_dynamics}, since $\pref(t+1)$ is a convex combination of $\pref(t)$ and $c(t)$. The inverse temperature $\beta$ sets how rational the choices are, from uniform ($\beta=0$) to always choosing the best content ($\beta\to\infty$); see \citet{fontanExploringRationalityProspect2024} for estimates in a population. We use a single value of $\beta$ and leave the sensitivity to $\beta$ for future work.

\paragraph{Full-Information Curators.}
The optimal and receding-horizon curators know $r$, $f$ and the parameter $\param_a$ or $\param_b$ of each user. We compute them per group by backward dynamic programming, with value functions on the $61\times61$ grid over $\Pref$ and bilinear interpolation between the grid points. With $V(T,\cdot)\equiv0$ and
\begin{equation}
	Q(t,\pref,c) = r(\pref,c) + V\big(t+1,f(\pref,c;\param)\big),
	\label{eq:sim_q}
\end{equation}
the unconstrained curator shows only a maximizer $c^\ast$ of $Q(t,\pref,\cdot)$, i.e., $\mu=\mathbf{1}_{\{c^\ast\}}$, and $V(t,\pref)=\max_c Q(t,\pref,c)$. The constrained curator solves at every step the problem of Proposition~\ref{prop:myopic} with $r(\pref,\cdot)$ replaced by $Q(t,\pref,\cdot)$. Its exposure is $\mu=\exp\big(\eta\,Q(t,\pref,\cdot)\big)$ with $\eta\geq0$ such that the constraint \eqref{eq:kl_agency_constraint} is active. The receding-horizon curator \eqref{eq:mpc_curator} is the constrained curator with $V(t+1,\cdot)$ replaced by the value with $\min(H,T-t)-1$ steps left. Since $f$ does not depend on time, all these values come from a single $H$-step recursion. In closed loop, each curator evaluates \eqref{eq:sim_q} at the current preference $\pref(t)$ of the user.

\paragraph{Learned Curator.}
The PPO curator knows none of $r$, $f$, $\pref(t)$ or the group of the user. At every step it either leaves the exposure uniform or boosts one square window $W\subseteq\C$ by $\mu(c)=\exp\big(L(\varepsilon)\,\mathbf{1}_W(c)\big)$, where $L(\varepsilon)$ is as in Corollary~\ref{cor:range}. Hence every action satisfies the agency constraint for every user. The windows have side length $0.1$, $0.2$ or $0.4$ and centers $\big((i+\tfrac12)/7,\,(j+\tfrac12)/7\big)$, $i,j=0,\dots,6$, which gives $148$ actions. The curator observes three moving averages of the past choices, $e_k(t+1)=e_k(t)+\lambda_k\big(c(t)-e_k(t)\big)$ with $\lambda_k\in\{0.2,0.5,0.8\}$ and $e_k(0)=\pref^0$, applied componentwise in each axis, together with the last choice, the last realized reward and $t/T$. By \eqref{eq:2d_dynamics}, the preference of both groups is one of these moving averages in each axis. The training reward is the realized reward $r(\pref(t),c(t))$, normalized by its standard deviation without curation, and every training episode is a new user whose group is drawn uniformly. We use PPO from Stable-Baselines3 \citep{raffinStableBaselines3ReliableReinforcement2021} with its default hyperparameters, separate multi-layer perceptrons (MLPs) as policy and value networks, and the discount $\gamma=1$ or $\gamma=0.9$. For evaluation, the policy takes its most likely action.

\paragraph{Evaluation.}
Each curator is evaluated on $10^4$ users per group starting at $\pref^0$. Along the realized trajectory of a user, its lifetime reward is $\sum_{t=0}^{T-1}\E_{c\sim\sigma(\cdot\mid\mu(t),\pref(t))}[r(\pref(t),c)]$, and the used budget is the KL divergence at the true $\pref(t)$, averaged over $t$, divided by $\varepsilon$. The reward gain in Figure~\ref{fig:methods-groups-compact} is $(R-R^{\mathrm{ref}})/(R^{\mathrm{unc}}-R^{\mathrm{ref}})$, where $R$, $R^{\mathrm{ref}}$ and $R^{\mathrm{unc}}$ are the mean lifetime rewards of the curator, without curation and of the unconstrained optimal curator. For PPO, the bands of all three quantities are 95\% Student-$t$ intervals over the five training seeds. For the full-information curators, only the reward gain has a band, the 95\% interval over the test users. We compute $W_1$ between the preferences of the curated and uncurated users, with both groups together (Figures~\ref{fig:trajectories-groups} and~\ref{fig:methods-groups-compact}) and per group (Figure~\ref{fig:trajectories-groups}), binned on a $100\times100$ grid over $\Pref$, exactly with the network simplex solver of POT \citep{flamaryPOTPythonOptimal2021}. The binning changes $W_1$ by at most $\sqrt2/100\approx0.014$. In Figure~\ref{fig:trajectories-groups}, the reward bands are the 25--75\% quantiles of the realized reward $r(\pref(t),c(t))$ over $10^3$ further users per group, and the trajectories are five of them.

\begin{table}[t]
	\centering
	\caption{Parameters of the simulations in Section~\ref{sec:simulations}.}
	\label{tab:sim-params}
	\vspace{0.5\baselineskip}
	\small
	\begin{tabular}{|l|l|l|}
		\hline
		& Parameter & Value \\
		\hline\hline
		Model & preferences, content & $\Pref=\C=[0,1]^2$, $\C$ on a $61\times61$ grid \\
		\cline{2-3}
		& dynamics \eqref{eq:2d_dynamics} & $\param_a=(0.8,\,0.2)$, $\param_b=(0.2,\,0.8)$, half of the users each \\
		\cline{2-3}
		& reward \eqref{eq:reward_2d} & $m_A=(0.75,\,0.3)$, $m_B=(0.35,\,0.8)$, $m_C=(0.25,\,0.25)$, \\
		& & $w_A=0.8$, $w_B=1$, $w_C=0.6$, $s=0.2$ \\
		\cline{2-3}
		& inverse temperature, lifetime & $\beta=10$, $T=50$ \\
		\cline{2-3}
		& initial preference & $\pref^0=(0.3,\,0.3)$ \\
		\hline
		Curators & influence budget & $\varepsilon=0.3$ (Fig.~\ref{fig:trajectories-groups}); $\varepsilon\in\{0.001,0.003,0.01,0.03,0.1,0.15,$ \\
		& & $0.2,0.25,0.3,0.5,0.7,1\}$ (Fig.~\ref{fig:methods-groups-compact}) \\
		\cline{2-3}
		& receding horizon & $H=5$ \\
		\cline{2-3}
		& window boost & $L(0.3)=1.575$; $L(\varepsilon)\in[0.089,\,2.988]$ for $\varepsilon\in[0.001,1]$ \\
		\hline
		PPO & policy and value network & separate MLPs, 2 hidden layers of 64 units, $\tanh$ \\
		\cline{2-3}
		& learning rate, clip range & $3\cdot 10^{-4}$, $0.2$ \\
		\cline{2-3}
		& rollout, minibatch, epochs & $2048$ steps $\times$ 8 parallel users, $64$, $10$ \\
		\cline{2-3}
		& discount & $\gamma\in\{1,\,0.9\}$ ($\gamma=1$ in Fig.~\ref{fig:trajectories-groups}) \\
		\cline{2-3}
		& training steps & $10^7$ (Fig.~\ref{fig:trajectories-groups}), $6\cdot10^6$ (Fig.~\ref{fig:methods-groups-compact}) \\
		\cline{2-3}
		& training seeds & $1$ (Fig.~\ref{fig:trajectories-groups}), $5$ per $\varepsilon$ and $\gamma$ (Fig.~\ref{fig:methods-groups-compact}) \\
		\hline
		Evaluation & test users & $10^4$ per group, plus $10^3$ for the bands in Fig.~\ref{fig:trajectories-groups} \\
		\cline{2-3}
		& $W_1$ binning & $100\times100$ \\
		\hline
	\end{tabular}
\end{table}

\clearpage

\section{Illustration of the Agency Constraint \eqref{eq:kl_agency_constraint}}\label{app:kl-intuition}
\begin{figure}[!ht]
	\centering
	\begin{tikzpicture}
\definecolor{cref}{HTML}{6E6E6E}
\definecolor{csigma}{HTML}{0072B2}
\definecolor{cmu}{HTML}{E69F00}
\definecolor{creward}{HTML}{000000}
\definecolor{centropy}{HTML}{D55E00}
\definecolor{cexpr}{HTML}{009E73}

\pgfplotsset{
  oned/.style={scale only axis, anchor=south west, xmin=0, xmax=1,
    axis x line*=bottom, axis y line*=left, axis line style={-},
    tick align=outside, tick style={black, thin}, major tick length=2pt,
    every tick label/.append style={font=\scriptsize},
    label style={font=\footnotesize}, title style={font=\footnotesize, align=center},
    ylabel style={at={($(axis description cs:0,0.5)+(-0.62cm,0)$)}, anchor=south},
    scaled y ticks=false, yticklabel style={/pgf/number format/fixed},
    xticklabel style={/pgf/number format/fixed}, clip=false},
  mupanel/.style={oned, ymin=0, ymax=1.15, ytick={0,1}, xticklabels={}},
  densitypanel/.style={oned, ymin=0, try min ticks=3},
  rewardpanel/.style={oned, xtick={0,0.5,1}, ytick={0,0.5,1}},
  refline/.style={cref, line width=0.9pt},
  sigmaline/.style={csigma, line width=1.3pt},
  muline/.style={cmu, line width=1.1pt},
}

\begin{axis}[rewardpanel, at={(0.900cm,0.000cm)}, width=2.1cm, height=2.8cm,
  ylabel={$r(c)$}, ymin=-0.05, ymax=1.05, xlabel={content $c$}]
  \addplot[creward, line width=1pt] table[x=c, y=r] {figures/data/kl_filters/reward.dat};

\end{axis}
\begin{axis}[mupanel, at={(4.000cm,2.100cm)}, width=3.0cm, height=0.7cm, title={$\KL=0.12$}, ylabel={$\mu$}]
  \addplot[draw=none, fill=cmu, fill opacity=0.35] table[x=c, y=mu] {figures/data/kl_filters/high_reward.dat} \closedcycle;
  \addplot[muline] table[x=c, y=mu] {figures/data/kl_filters/high_reward.dat};
\end{axis}
\begin{axis}[densitypanel, at={(4.000cm,0.000cm)}, width=3.0cm, height=1.9cm, ymax=10.85, ylabel={density}, xlabel={content $c$}, legend style={draw=none, fill=none, font=\scriptsize, at={(0.02,0.98)}, anchor=north west, row sep=-2pt, inner sep=1pt}, legend cell align=left]
  \addplot[draw=none, fill=cref, fill opacity=0.18, forget plot] table[x=c, y=pi] {figures/data/kl_filters/high_reward.dat} \closedcycle;
  \addplot[draw=none, name path=pi, forget plot] table[x=c, y=pi] {figures/data/kl_filters/high_reward.dat};
  \addplot[draw=none, name path=sigma, forget plot] table[x=c, y=sigma] {figures/data/kl_filters/high_reward.dat};
  \addplot[csigma, fill opacity=0.3, forget plot] fill between[of=pi and sigma];
  \addplot[refline] table[x=c, y=pi] {figures/data/kl_filters/high_reward.dat};
  \addplot[sigmaline] table[x=c, y=sigma] {figures/data/kl_filters/high_reward.dat};
  \legend{$\piref$, $\sigma\propto\mu\,\piref$}
\end{axis}
\begin{axis}[mupanel, at={(7.800cm,2.100cm)}, width=3.0cm, height=0.7cm, title={$\KL=0.32$}]
  \addplot[draw=none, fill=cmu, fill opacity=0.35] table[x=c, y=mu] {figures/data/kl_filters/highest_peak.dat} \closedcycle;
  \addplot[muline] table[x=c, y=mu] {figures/data/kl_filters/highest_peak.dat};
\end{axis}
\begin{axis}[densitypanel, at={(7.800cm,0.000cm)}, width=3.0cm, height=1.9cm, ymax=13.31, xlabel={content $c$}]
  \addplot[draw=none, fill=cref, fill opacity=0.18, forget plot] table[x=c, y=pi] {figures/data/kl_filters/highest_peak.dat} \closedcycle;
  \addplot[draw=none, name path=pi, forget plot] table[x=c, y=pi] {figures/data/kl_filters/highest_peak.dat};
  \addplot[draw=none, name path=sigma, forget plot] table[x=c, y=sigma] {figures/data/kl_filters/highest_peak.dat};
  \addplot[csigma, fill opacity=0.3, forget plot] fill between[of=pi and sigma];
  \addplot[refline] table[x=c, y=pi] {figures/data/kl_filters/highest_peak.dat};
  \addplot[sigmaline] table[x=c, y=sigma] {figures/data/kl_filters/highest_peak.dat};

\end{axis}
\begin{axis}[mupanel, at={(11.600cm,2.100cm)}, width=3.0cm, height=0.7cm, title={$\KL=1.81$}]
  \addplot[draw=none, fill=cmu, fill opacity=0.35] table[x=c, y=mu] {figures/data/kl_filters/lower_peak.dat} \closedcycle;
  \addplot[muline] table[x=c, y=mu] {figures/data/kl_filters/lower_peak.dat};
\end{axis}
\begin{axis}[densitypanel, at={(11.600cm,0.000cm)}, width=3.0cm, height=1.9cm, ymax=13.09, xlabel={content $c$}]
  \addplot[draw=none, fill=cref, fill opacity=0.18, forget plot] table[x=c, y=pi] {figures/data/kl_filters/lower_peak.dat} \closedcycle;
  \addplot[draw=none, name path=pi, forget plot] table[x=c, y=pi] {figures/data/kl_filters/lower_peak.dat};
  \addplot[draw=none, name path=sigma, forget plot] table[x=c, y=sigma] {figures/data/kl_filters/lower_peak.dat};
  \addplot[csigma, fill opacity=0.3, forget plot] fill between[of=pi and sigma];
  \addplot[refline] table[x=c, y=pi] {figures/data/kl_filters/lower_peak.dat};
  \addplot[sigmaline] table[x=c, y=sigma] {figures/data/kl_filters/lower_peak.dat};

\end{axis}
\end{tikzpicture}
	\caption{Filters $\mu=\mathbf{1}_A$ from Section~\ref{sec:diversity_vs_reward} that show only the content in a set $A\subseteq\C$, for the reward of Figure~\ref{fig:reward-eps} with $\beta=5$ (left). Columns: $A$ is the high-reward content, only its part at the highest peak, or only its part at the lower peak. Top: Exposure $\mu$. Bottom: Reference choice $\piref$ (grey) and curated choice $\sigma\propto\mu\,\piref$ (blue), with the difference shaded. $\KL(\sigma\,\|\,\piref)=-\log\piref(A)$ grows quickly when $A$ hides content that the user would likely choose.}
	\label{fig:kl-filters}
\end{figure}
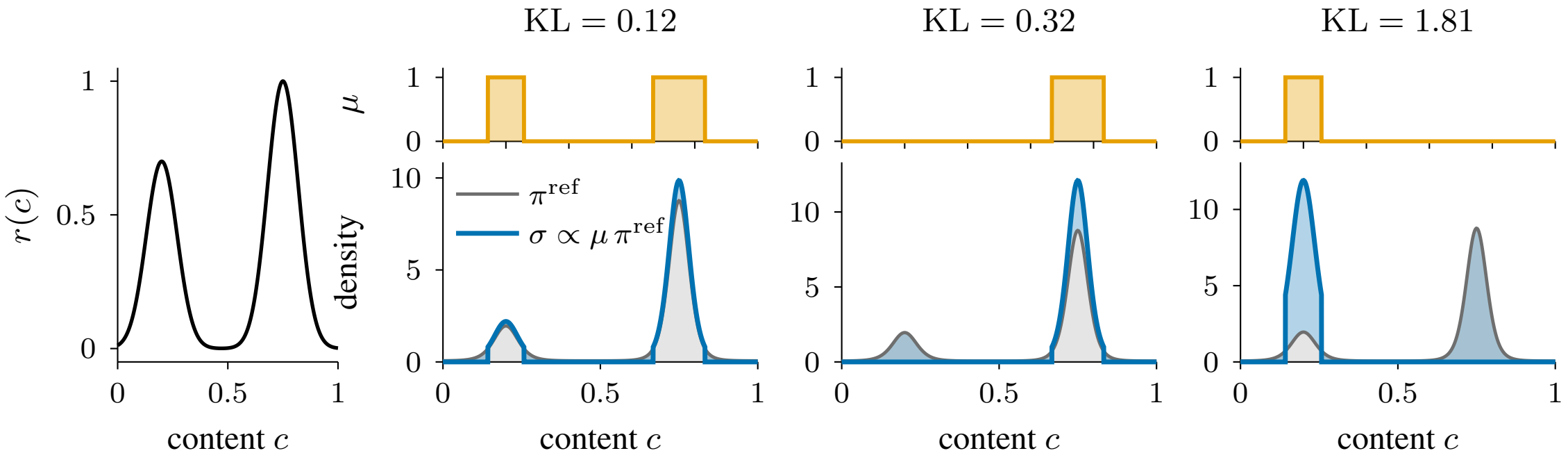
\clearpage

\section{Illustration of Theorem~\ref{thm:range}}\label{app:range-intuition}
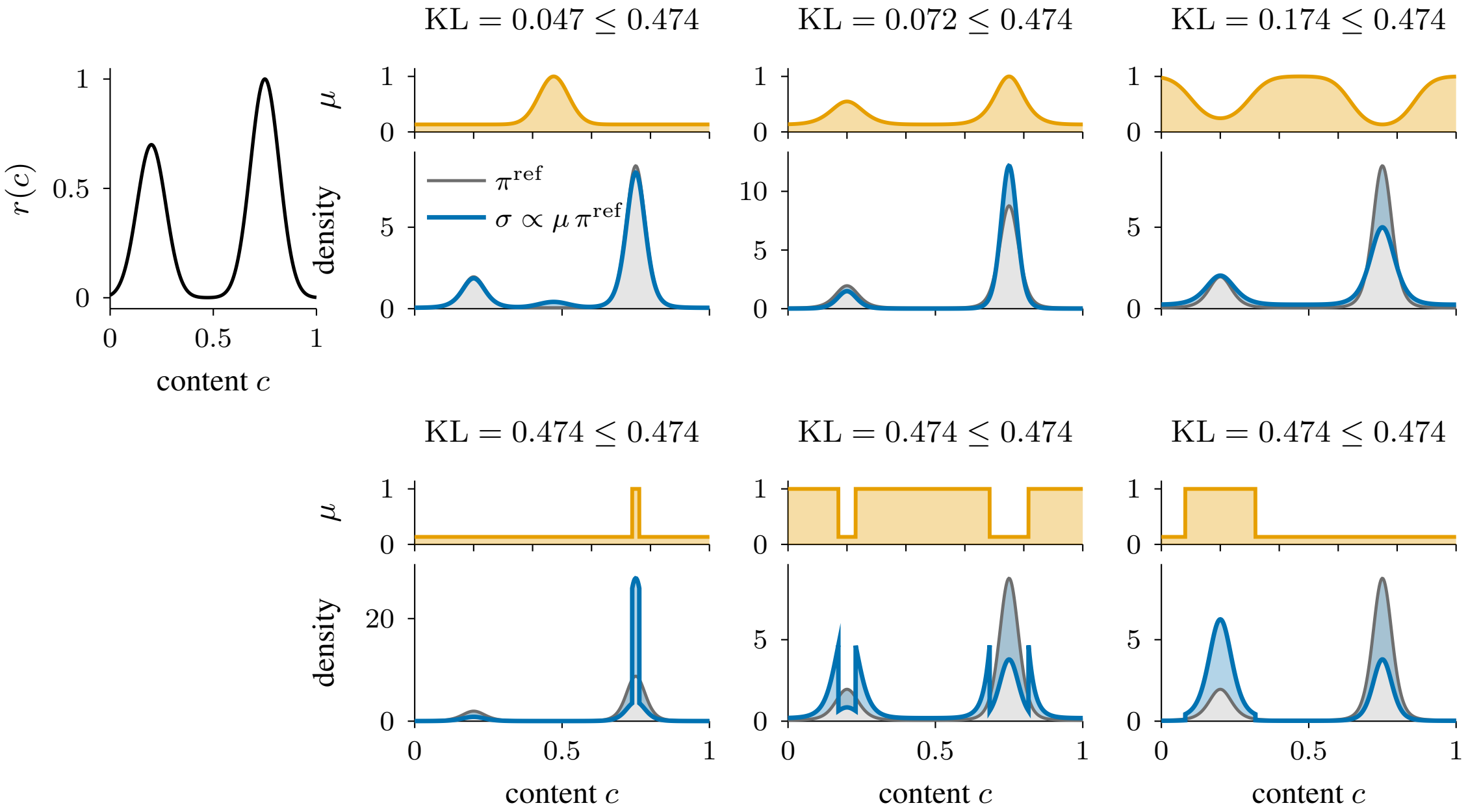
\begin{figure}[!ht]
	\centering
	\begin{tikzpicture}
\definecolor{cref}{HTML}{6E6E6E}
\definecolor{csigma}{HTML}{0072B2}
\definecolor{cmu}{HTML}{E69F00}
\definecolor{creward}{HTML}{000000}
\definecolor{centropy}{HTML}{D55E00}
\definecolor{cexpr}{HTML}{009E73}

\pgfplotsset{
  oned/.style={scale only axis, anchor=south west, xmin=0, xmax=1,
    axis x line*=bottom, axis y line*=left, axis line style={-},
    tick align=outside, tick style={black, thin}, major tick length=2pt,
    every tick label/.append style={font=\scriptsize},
    label style={font=\footnotesize}, title style={font=\footnotesize, align=center},
    ylabel style={at={($(axis description cs:0,0.5)+(-0.62cm,0)$)}, anchor=south},
    scaled y ticks=false, yticklabel style={/pgf/number format/fixed},
    xticklabel style={/pgf/number format/fixed}, clip=false},
  mupanel/.style={oned, ymin=0, ymax=1.15, ytick={0,1}, xticklabels={}},
  densitypanel/.style={oned, ymin=0, try min ticks=3},
  rewardpanel/.style={oned, xtick={0,0.5,1}, ytick={0,0.5,1}},
  refline/.style={cref, line width=0.9pt},
  sigmaline/.style={csigma, line width=1.3pt},
  muline/.style={cmu, line width=1.1pt},
}

\begin{axis}[rewardpanel, at={(0.900cm,4.200cm)}, width=2.1cm, height=2.45cm,
  ylabel={$r(c)$}, ymin=-0.05, ymax=1.05, xlabel={content $c$}]
  \addplot[creward, line width=1pt] table[x=c, y=r] {figures/data/range_bound/reward.dat};

\end{axis}
\begin{axis}[mupanel, at={(4.000cm,6.000cm)}, width=3.0cm, height=0.65cm, title={$\KL=0.047\leq0.474$}, ylabel={$\mu$}]
  \addplot[draw=none, fill=cmu, fill opacity=0.35] table[x=c, y=mu] {figures/data/range_bound/niche.dat} \closedcycle;
  \addplot[muline] table[x=c, y=mu] {figures/data/range_bound/niche.dat};
\end{axis}
\begin{axis}[densitypanel, at={(4.000cm,4.200cm)}, width=3.0cm, height=1.6cm, ymax=9.643, ylabel={density}, xticklabels={}, legend style={draw=none, fill=none, font=\scriptsize, at={(0.02,0.98)}, anchor=north west, row sep=-2pt, inner sep=1pt}, legend cell align=left]
  \addplot[draw=none, fill=cref, fill opacity=0.18, forget plot] table[x=c, y=pi] {figures/data/range_bound/niche.dat} \closedcycle;
  \addplot[draw=none, name path=pi, forget plot] table[x=c, y=pi] {figures/data/range_bound/niche.dat};
  \addplot[draw=none, name path=sigma, forget plot] table[x=c, y=sigma] {figures/data/range_bound/niche.dat};
  \addplot[csigma, fill opacity=0.3, forget plot] fill between[of=pi and sigma];
  \addplot[refline] table[x=c, y=pi] {figures/data/range_bound/niche.dat};
  \addplot[sigmaline] table[x=c, y=sigma] {figures/data/range_bound/niche.dat};
  \legend{$\piref$, $\sigma\propto\mu\,\piref$}
\end{axis}
\begin{axis}[mupanel, at={(7.800cm,6.000cm)}, width=3.0cm, height=0.65cm, title={$\KL=0.072\leq0.474$}]
  \addplot[draw=none, fill=cmu, fill opacity=0.35] table[x=c, y=mu] {figures/data/range_bound/tilt.dat} \closedcycle;
  \addplot[muline] table[x=c, y=mu] {figures/data/range_bound/tilt.dat};
\end{axis}
\begin{axis}[densitypanel, at={(7.800cm,4.200cm)}, width=3.0cm, height=1.6cm, ymax=13.39, xticklabels={}]
  \addplot[draw=none, fill=cref, fill opacity=0.18, forget plot] table[x=c, y=pi] {figures/data/range_bound/tilt.dat} \closedcycle;
  \addplot[draw=none, name path=pi, forget plot] table[x=c, y=pi] {figures/data/range_bound/tilt.dat};
  \addplot[draw=none, name path=sigma, forget plot] table[x=c, y=sigma] {figures/data/range_bound/tilt.dat};
  \addplot[csigma, fill opacity=0.3, forget plot] fill between[of=pi and sigma];
  \addplot[refline] table[x=c, y=pi] {figures/data/range_bound/tilt.dat};
  \addplot[sigmaline] table[x=c, y=sigma] {figures/data/range_bound/tilt.dat};

\end{axis}
\begin{axis}[mupanel, at={(11.600cm,6.000cm)}, width=3.0cm, height=0.65cm, title={$\KL=0.174\leq0.474$}]
  \addplot[draw=none, fill=cmu, fill opacity=0.35] table[x=c, y=mu] {figures/data/range_bound/anti_tilt.dat} \closedcycle;
  \addplot[muline] table[x=c, y=mu] {figures/data/range_bound/anti_tilt.dat};
\end{axis}
\begin{axis}[densitypanel, at={(11.600cm,4.200cm)}, width=3.0cm, height=1.6cm, ymax=9.643, xticklabels={}]
  \addplot[draw=none, fill=cref, fill opacity=0.18, forget plot] table[x=c, y=pi] {figures/data/range_bound/anti_tilt.dat} \closedcycle;
  \addplot[draw=none, name path=pi, forget plot] table[x=c, y=pi] {figures/data/range_bound/anti_tilt.dat};
  \addplot[draw=none, name path=sigma, forget plot] table[x=c, y=sigma] {figures/data/range_bound/anti_tilt.dat};
  \addplot[csigma, fill opacity=0.3, forget plot] fill between[of=pi and sigma];
  \addplot[refline] table[x=c, y=pi] {figures/data/range_bound/anti_tilt.dat};
  \addplot[sigmaline] table[x=c, y=sigma] {figures/data/range_bound/anti_tilt.dat};

\end{axis}
\begin{axis}[mupanel, at={(4.000cm,1.800cm)}, width=3.0cm, height=0.65cm, title={$\KL=0.474\leq0.474$}, ylabel={$\mu$}]
  \addplot[draw=none, fill=cmu, fill opacity=0.35] table[x=c, y=mu] {figures/data/range_bound/boost.dat} \closedcycle;
  \addplot[muline] table[x=c, y=mu] {figures/data/range_bound/boost.dat};
\end{axis}
\begin{axis}[densitypanel, at={(4.000cm,0.000cm)}, width=3.0cm, height=1.6cm, ymax=30.64, ylabel={density}, xlabel={content $c$}]
  \addplot[draw=none, fill=cref, fill opacity=0.18, forget plot] table[x=c, y=pi] {figures/data/range_bound/boost.dat} \closedcycle;
  \addplot[draw=none, name path=pi, forget plot] table[x=c, y=pi] {figures/data/range_bound/boost.dat};
  \addplot[draw=none, name path=sigma, forget plot] table[x=c, y=sigma] {figures/data/range_bound/boost.dat};
  \addplot[csigma, fill opacity=0.3, forget plot] fill between[of=pi and sigma];
  \addplot[refline] table[x=c, y=pi] {figures/data/range_bound/boost.dat};
  \addplot[sigmaline] table[x=c, y=sigma] {figures/data/range_bound/boost.dat};

\end{axis}
\begin{axis}[mupanel, at={(7.800cm,1.800cm)}, width=3.0cm, height=0.65cm, title={$\KL=0.474\leq0.474$}]
  \addplot[draw=none, fill=cmu, fill opacity=0.35] table[x=c, y=mu] {figures/data/range_bound/low_boost.dat} \closedcycle;
  \addplot[muline] table[x=c, y=mu] {figures/data/range_bound/low_boost.dat};
\end{axis}
\begin{axis}[densitypanel, at={(7.800cm,0.000cm)}, width=3.0cm, height=1.6cm, ymax=9.643, xlabel={content $c$}]
  \addplot[draw=none, fill=cref, fill opacity=0.18, forget plot] table[x=c, y=pi] {figures/data/range_bound/low_boost.dat} \closedcycle;
  \addplot[draw=none, name path=pi, forget plot] table[x=c, y=pi] {figures/data/range_bound/low_boost.dat};
  \addplot[draw=none, name path=sigma, forget plot] table[x=c, y=sigma] {figures/data/range_bound/low_boost.dat};
  \addplot[csigma, fill opacity=0.3, forget plot] fill between[of=pi and sigma];
  \addplot[refline] table[x=c, y=pi] {figures/data/range_bound/low_boost.dat};
  \addplot[sigmaline] table[x=c, y=sigma] {figures/data/range_bound/low_boost.dat};

\end{axis}
\begin{axis}[mupanel, at={(11.600cm,1.800cm)}, width=3.0cm, height=0.65cm, title={$\KL=0.474\leq0.474$}]
  \addplot[draw=none, fill=cmu, fill opacity=0.35] table[x=c, y=mu] {figures/data/range_bound/peak_boost.dat} \closedcycle;
  \addplot[muline] table[x=c, y=mu] {figures/data/range_bound/peak_boost.dat};
\end{axis}
\begin{axis}[densitypanel, at={(11.600cm,0.000cm)}, width=3.0cm, height=1.6cm, ymax=9.643, xlabel={content $c$}]
  \addplot[draw=none, fill=cref, fill opacity=0.18, forget plot] table[x=c, y=pi] {figures/data/range_bound/peak_boost.dat} \closedcycle;
  \addplot[draw=none, name path=pi, forget plot] table[x=c, y=pi] {figures/data/range_bound/peak_boost.dat};
  \addplot[draw=none, name path=sigma, forget plot] table[x=c, y=sigma] {figures/data/range_bound/peak_boost.dat};
  \addplot[csigma, fill opacity=0.3, forget plot] fill between[of=pi and sigma];
  \addplot[refline] table[x=c, y=pi] {figures/data/range_bound/peak_boost.dat};
  \addplot[sigmaline] table[x=c, y=sigma] {figures/data/range_bound/peak_boost.dat};

\end{axis}
\end{tikzpicture}
	\caption{Exposures $\mu$ with the same $L=\log(\sup_c\mu(c)/\inf_c\mu(c))=2$ for the bimodal reward of Figure~\ref{fig:reward-eps} with $\beta=5$ (left), ordered by $\KL(\sigma\,\|\,\piref)$. Top of each panel: $\mu$, scaled to maximum $1$. Bottom: $\piref$ (grey) and $\sigma\propto\mu\,\piref$ (blue), with the difference shaded. The titles compare the KL with the bound $\bar\varepsilon(2)\approx0.474$ of Theorem~\ref{thm:range}.}
	\label{fig:range-bound}
\end{figure}

\end{document}